\documentclass[12pt,onecolumn,draftclsnofoot]{IEEEtran}
\usepackage[T1]{fontenc}
\usepackage{amsmath,amssymb,microtype}
\usepackage{cite}
\usepackage{amsthm}
\usepackage{mathrsfs}
\usepackage{dsfont}
\usepackage[hidelinks,bookmarksnumbered=true]{hyperref}
\hypersetup{pdftitle={A Generalized PPT Criterion for Zero Quantum Capacity},
 pdfsubject={Unassisted quantum communication and superactivation},
 pdfkeywords={quantum capacity, partial transpose, private capacity, superactivation}}

\newtheorem{theorem}{Theorem}
\newtheorem{lemma}[theorem]{Lemma}
\newtheorem{proposition}[theorem]{Proposition}
\newtheorem{corollary}[theorem]{Corollary}

\newcommand{\N}{\mathcal N}
\newcommand{\M}{\mathcal M}
\newcommand{\V}{\mathcal V}
\newcommand{\cert}{\mathfrak C}
\newcommand{\J}{\mathscr{J}}
\newcommand{\one}{\mathds{1}}

\newcommand{\ket}[1]{\lvert #1\rangle}
\newcommand{\bra}[1]{\langle #1\rvert}
\newcommand{\proj}[1]{\ket{#1}\bra{#1}}

\DeclareMathOperator{\Tr}{Tr}
\DeclareMathOperator{\id}{id}
\DeclareMathOperator{\ran}{ran}

\title{A Generalized PPT Criterion for Zero Quantum Capacity}

\author{Zhen~Wu\thanks{Zhen Wu is with the School of Mathematics and Statistics, Key Laboratory of Engineering Modeling and Statistical Computation of Hainan Province, Hainan University, Haikou 570228, China (e-mail: wzmath@hainanu.edu.cn).}}

\begin{document}
\maketitle
\begin{abstract}
Positive partial transpose provides a fundamental sufficient condition for zero quantum capacity. We generalize this criterion by imposing positivity under partial transposition on an auxiliary operator dominated by the Choi matrix tensored with an identity operator. A compression constraint preserves the matrix elements required to evaluate entanglement fidelity. The resulting semidefinite criterion is closed under convex combinations and tensor products and establishes an exponential strong converse at zero quantum capacity. As an application, we prove that every channel of a special class in their four-dimensional family has zero quantum capacity. These channels have negative partial transpose and strictly positive private capacity. Combined with their previously established joint communication rates, our result establishes superactivation of quantum capacity. We further show that the generalized criterion and the complete observable shadowing criterion are incomparable.
\end{abstract}
\begin{IEEEkeywords}
Partial transpose, private capacity, quantum capacity, semidefinite programming, superactivation.
\end{IEEEkeywords}

\section{Introduction}
Determining whether a quantum channel has positive quantum capacity is a fundamental problem in quantum Shannon theory~\cite{wilde,WatrousTQI}. The quantum capacity of a channel is characterized by the regularized coherent information~\cite{Hashing,InforTrans,LSD1,LSD2,LSD3}. Consequently, a single input state with positive coherent information at some finite blocklength suffices to establish positive quantum capacity. Establishing zero quantum capacity, however, requires ruling out positive coherent information at every blocklength. This asymmetry is particularly significant in light of the result of Cubitt \emph{et al.}~\cite{UnboundedQ}, who showed that an arbitrarily large number of channel uses may be required to detect positive quantum capacity.

Two well-established classes of channels with zero quantum capacity are antidegradable channels~\cite{AdditiveExtension} and positive partial transpose (PPT) channels~\cite{Horodeckichannel1,HorodeckiChannel2,Horodeckichannel3,Horodeckichannel4}. For an antidegradable channel, the receiver's output can be reconstructed from the environment's output, and the impossibility of reliable quantum transmission follows from the no-cloning principle. For a PPT channel, the composition of the channel with
transposition is completely positive, and the vanishing of quantum capacity follows from the transposition bound of Holevo and Werner~\cite{TranspositionBound}. These two criteria capture distinct mechanisms for the impossibility of quantum communication.

Recently, Zhu and Wang~\cite{ZhuWang} introduced the notion of complete observable shadowing, which relaxes the requirement of physical reconstruction underlying antidegradability. They established that a channel has zero quantum and private capacities whenever its complementary channel completely shadows its observables. Their construction yields a channel that is neither antidegradable nor PPT, yet has zero quantum capacity. This raises the question of whether a relaxation of the PPT criterion can certify zero quantum capacity even when the private capacity is positive.

Das, B\"auml, and Horodecki~\cite{DasBaeumlHorodecki2026} introduced a family of channels $\{\M_p\}$ with input and output dimension four. For every $p\in(0,1/12000]$, the Choi state of $\M_p$ has negative partial transpose (NPT), and the channel has strictly positive private capacity~\cite{DasBaeumlHorodecki2026}. These properties exclude both the PPT criterion and antidegradability, as well as the complete observable shadowing criterion of Zhu and Wang. Nevertheless, for every positive integer $N$, Das \emph{et al.} established the existence of a parameter $p_N>0$ such that
\[
 Q^{(1)}(\M_{p_N}^{\otimes n})=0,
 \qquad 1\leq n\leq N,
\]
where $Q^{(1)}$ denotes the optimized coherent information~\cite{DasBaeumlHorodecki2026}. They further showed that $Q(\M_{p_N})$ approaches zero as $N$ increases. Since the parameter $p_N$ depends on the prescribed
blocklength $N$, these results leave open whether any fixed positive parameter yields a channel with exactly zero quantum capacity.

In this work, we introduce a generalized PPT criterion for zero quantum capacity and use it to resolve this problem throughout the entire parameter interval. Our approach is motivated by the observation that the PPT condition on the physical channel output can be relaxed by introducing an auxiliary positive semidefinite operator. Specifically, we impose the PPT condition on an operator dominated by the Choi matrix of the channel tensored with an identity operator. An additional compression constraint preserves the matrix elements required to evaluate the entanglement fidelity. This allows us to apply the reduction criterion~\cite{reduction} to the auxiliary operator even when the physical channel output is NPT.

The resulting criterion takes the form of a semidefinite programming problem involving a single use of the channel~\cite{SDPBoundQ,SDPBoundQ2,Fang2021}. We prove that the class of channels satisfying this criterion contains all PPT channels and is closed under convex combinations and tensor products. Furthermore, for every $(n,d)$ unassisted quantum communication code over a channel in this class, the entanglement fidelity satisfies
\[
 F_e\leq\frac{1}{\sqrt d}.
\]
This uniform bound establishes an exponential strong converse at zero quantum capacity and holds for arbitrary joint encoding and decoding operations.

As our main application, we construct an explicit certificate for the NPT Werner component of the channel family introduced by Das \emph{et al.} Exploiting the closure of our criterion under convex combinations and
tensor products, we establish that
\[
 Q(\M_p)=0,\qquad
 \forall\,p\in(0,1/12000].
\]
Thus, every channel in this family with a strictly positive parameter has zero quantum capacity and strictly positive private capacity. Combined with the positive joint communication rate established by Das \emph{et al.} in~\cite{DasBaeumlHorodecki2026}, our result yields superactivation of quantum capacity with a four-dimensional half-erasure channel, in the sense of Smith and Yard~\cite{superactivation}. We further establish that the generalized PPT criterion and the complete observable shadowing criterion of Zhu and Wang are incomparable.

The remainder of this paper is organized as follows. Section~II introduces the generalized PPT criterion and establishes the corresponding strong converse. Section~III presents an explicit construction that resolves the open problem~S4 in~\cite{DasBaeumlHorodecki2026}. Section~IV discusses the implications for superactivation and the relationship with complete observable shadowing.

\section{A Generalized PPT Criterion}\label{sec:criterion}

\subsection{Notation and operational setting}

All systems are finite dimensional, and logarithms are to base two unless indicated otherwise. A channel $\N:A\to B$ is a completely positive trace-preserving map on operators. Let $d_X$ be the dimension of $X$, and $\{|j\rangle\}$ be a fixed computational basis of $X$. Let $\ket{\Omega_d} = \sum_{j=0}^{d-1}\ket{j}\ket{j}$ be the unnormalized maximally entangled vector on two $d$-dimensional systems, and let $\ket{\phi_d}$ be its normalized version and denote the corresponding pure state by $\Phi_d = \proj{\phi_d}$.

The unnormalized Choi matrix of a quantum channel $\N$ is defined by
\[
 \J_{\N}=\sum_{i,j=0}^{d_A-1} \ket{i}\bra{j}_A\otimes\N(\ket{i}\bra{j}),
\]
and let $\frac{1}{d_A}\J_{\N}$ be its normalized version. Given a composition system $AB$, the map $\Gamma_A$ denotes partial transpose on $A$, and $\mathsf T$ denotes ordinary matrix transpose. A positive partial transpose (PPT) channel is one for which its Choi matrice has positive partial transpose $\J_{\N}^{\Gamma_A}\succeq0$. 

An $(n,d_n)$ quantum communication code consists of an encoding channel
$\mathcal E_n:M_n\to A^{\otimes n}$ and a decoding channel $\mathcal D_n:B^{\otimes n}\to M_n$, where $\dim M_n=d_n$. The entanglement fidelity of the code is defined as~\cite{HSW2,quantumFidelity}
\begin{equation}\label{eq:fe}
 F_e^{(n)}=\Tr\!\left[\Phi_{d_n}
 (\id_{R_n}\otimes
 (\mathcal D_n\circ\N^{\otimes n}\circ\mathcal E_n))
 (\Phi_{d_n})\right],
\end{equation}
where $R_n$ is a reference system isomorphic to $M_n$. A rate $r\geq0$ is achievable if there exists a sequence of such codes satisfying
\[
 \liminf_{n\to\infty}\frac{\log d_n}{n}\geq r,
 \qquad \lim_{n\to\infty}F_e^{(n)}=1.
\]
The unassisted quantum capacity $Q(\N)$ is the supremum of all
achievable rates~\cite{LSD3}. By the quantum coding theorem~\cite{LSD3}, this operational definition is equivalent to the regularized coherent-information formula
\begin{equation}\label{eq:regularized}
 Q(\N)=\lim_{n\to\infty}\frac{1}{n}
 \max_{\rho_{A^n}} I_c(\rho_{A^n},\N^{\otimes n}),
\end{equation}
where $I_c(\rho,\N)=S(\N(\rho))-S(\N^c(\rho))$ is the coherent
information, $\N^c$ is a complementary channel of $\N$, and $S$
denotes the von Neumann entropy. 

In the following, we establish the condition for zero quantum capacity directly from the operational definition by deriving a uniform upper bound on the entanglement fidelity of arbitrary quantum communication codes.

\subsection{A generalized PPT criterion}

Let $C$ be a copy of system $B$, and $\ket{\Omega}_{BC}= \ket{\Omega_{d_B}} =  \sum_{j=0}^{d_B-1} \ket{j}_{B} \otimes \ket{j}_{C}$ be the unnormalized maximally entangled state. Let $W_{\N}=\J_{\N}\otimes \mathds{1}_C$. For any system $X$, define
\[
 V_X=\mathds{1}_X\otimes\ket{\Omega}_{BC}.
\]
The unnormalized vector gives $V_X^\dagger(L_{XB}\otimes \mathds{1}_C)V_X=\Tr_B L_{XB}$. In particular, $V_A^\dagger W_{\N}V_A=\one_A$.

\begin{theorem}[Generalized PPT criterion]\label{thm:criterion}
Let $\cert$ be the class of finite-dimensional quantum channels $\N:A\to B$ admitting a Hermitian operator $K$ on $A B C$, with $C\simeq B$, such that
\begin{equation}\label{eq:test}
 0\preceq K\preceq W_{\N},\qquad  K^{\Gamma_A}\succeq 0,\qquad
 V_A^\dagger K V_A=\one_A.
\end{equation}
Then $\cert$ contains all PPT channels and is closed under convex combinations and tensor products. Moreover, for every $\N\in\cert$, the entanglement fidelity of any $(n,d)$ unassisted quantum communication code satisfies
\begin{equation}\label{eq:converse}
 F_e^{(n)}\leq\frac{1}{\sqrt{d}}.
\end{equation}
In particular, every channel in $\cert$ has zero quantum capacity and satisfies an exponential strong converse property. Furthermore, $Q(\N\otimes\mathcal L)=0$ for any two channels $\N,\mathcal L\in\cert$.
\end{theorem}

The test has one matrix variable of order $d_A d_B^2$. The last constraint fixes a full block column of $K$. Indeed, $V_A^\dagger(W_{\N}-K)V_A=0$ and $W_{\N}-K\succeq0$ imply $(W_{\N}-K)^{1/2}V_A=0$. Consequently,
\begin{equation}\label{eq:column}
 K V_A=W_{\N}V_A .
\end{equation}
Thus the certificate can modify only the diagonal block on the orthogonal complement of $\ran V_A$. We use this freedom to impose positivity under partial transpose while preserving the matrix elements needed in~\eqref{eq:fe}.

\begin{proof}
For any PPT channel $\N$, choosing $K=W_{\N}$ immediately satisfies~\eqref{eq:test}. Let $\N_1,\N_2:A\to B$ be two channels in $\cert$ with corresponding certificates $K_1$ and $K_2$. By linearity, for every $\lambda\in[0,1]$, the operator
\[
 K_\lambda=\lambda K_1+(1-\lambda)K_2
\]
is a feasible certificate for the channel $\lambda\N_1+(1-\lambda)\N_2$. Thus $\cert$ is closed under convex combinations. Moreover, if $K_1$ and $K_2$ are feasible certificates for $\N_1$ and $\N_2$, respectively, then
\[
 0\preceq K_1\otimes K_2 \preceq W_{\N_1}\otimes W_{\N_2} = W_{\N_1\otimes\N_2},
\]
where the tensor factors are suitably regrouped. Since both the partial  ranspose and the compression in~\eqref{eq:test} factorize under tensor products, $K_1\otimes K_2$ is a feasible certificate for $\N_1\otimes\N_2$. In particular, $K^{\otimes n}$ certifies $\N^{\otimes n}$ for every  $n\geq1$. It therefore suffices to establish the fidelity bound for a single channel in $\cert$.

The key idea is to express the entanglement fidelity in terms
of an auxiliary PPT operator to which the reduction criterion
can be applied. Let $\Psi:A\to BC$ be the completely positive
map with Choi matrix $K$. For an arbitrary input state
$\zeta_{RA}$ with $d_R=d$, define
\[
 \rho_{RB}=(\id_R\otimes\N)(\zeta),\qquad
 \omega_{RBC}=(\id_R\otimes\Psi)(\zeta).
\]
Consider the linear map
\[
 \Delta(X)=\N(X)\otimes \one_C-\Psi(X).
\]
Since $\J_\Delta=W_{\N}-K\succeq0$, the map $\Delta$ is completely positive. Furthermore,~\eqref{eq:column} implies $\J_\Delta V_A=0$. Taking the $(i,j)$ block on $A$ gives
\[
 \Delta(\ket{i}\bra{j})\ket{\Omega}_{BC}=0
\]
for all $i,j$. Expanding the input state as $\zeta_{RA}=\sum_{i,j}\zeta_{ij}^{R}\otimes\ket{i}\bra{j}_A$ and using linearity, we obtain $0 \preceq \omega \preceq \rho_{RB}\otimes\one_C$ and
\begin{align}
 \omega V_R =\sum_{i,j}\zeta_{ij}^{R}\otimes
 \Psi(\ket{i}\bra{j})\ket{\Omega}_{BC} = \sum_{i,j}\zeta_{ij}^R\otimes \bigl(\N(\ket{i}\bra{j})\otimes\one_C\bigr)  \ket{\Omega}_{BC} =(\rho_{RB}\otimes\one_C)V_R.
 \label{eq:state}
\end{align}
In particular, although $\Psi$ need not be trace preserving, the second identity implies
\[
 V_R^\dagger\,\omega\, V_R = V_R^\dagger\,(\rho_{RB}\otimes \one_C)\, V_R = \rho_R,
\]
and hence $\Tr(V_R^\dagger\,\omega\, V_R) = 1$.

We next exploit the PPT property of the auxiliary operator.
Since
\[
 K^{\Gamma_{BC}} = (K^{\Gamma_A})^{\mathsf T}\succeq 0,
\]
the map $T_{BC}\circ\Psi$ is completely positive, where $T_{BC}$ denotes transposition on $BC$. Consequently, $\omega$ is PPT across the bipartition $R:BC$. Applying the reduction criterion~\cite{reduction} yields
\begin{equation}\label{eq:reduction}
 \omega\preceq \one_R\otimes\omega_{BC} \preceq \one_R\otimes\rho_B\otimes \one_C,
\end{equation}
where the first inequality follows by applying $X\mapsto\Tr(X)\one_R-X^{\mathsf T}$ on $R$ to $\omega^{\Gamma_R}$. This map is completely positive because its Choi matrix is the identity minus the swap. The second follows by tracing out $R$ in $\omega\preceq\rho_{RB}\otimes\one_C$.

For an arbitrary decoding channel $\mathcal D$ with output
dimension $d$, define
\[
 G = (\id_R\otimes\, \mathcal D^\dagger)(\Phi_d),
 \qquad Y=(G\otimes \one_C)V_R .
\]
Since $\mathcal D^\dagger$ is unital and completely positive,
we have
\[
 0\preceq G\preceq \one_{RB},
 \qquad \Tr_R G=\one_B/d.
\]
Using~\eqref{eq:state}, the overlap of the decoded state with $\Phi_d$ can be expressed as
\begin{align*}
 \Tr(\rho_{RB}\, G) = \Tr\!\left[V_R^\dagger
    (\rho_{RB}\otimes \one_C)(G\otimes \one_C)V_R\right] = \Tr(V_R^\dagger\,\omega\, Y).
\end{align*}
Applying the Cauchy--Schwarz inequality with respect to the
Hilbert--Schmidt inner product, followed by~\eqref{eq:reduction},
we obtain
\begin{align}
 |\Tr(\rho G)|^2 & \leq \Tr(V_R^\dagger\omega V_R) \Tr(Y^\dagger\omega Y) 
 = \Tr(Y^\dagger\omega Y) \nonumber\\
 & \leq \Tr\!\left[Y^\dagger (\one_R\otimes\rho_B\otimes \one_C)Y\right] 
 = \Tr\!\left[(\one_R\otimes\rho_B)G^2\right] \nonumber\\
 &\leq\Tr\!\left[(\one_R\otimes\rho_B)G\right] = \Tr(\rho_B\Tr_R G)=\frac1d .
 \label{eq:cs}
\end{align}
Here, the second equality follows from the partial-trace
identity for $V_R$ and cyclicity of the trace, and the last
inequality uses $G^2\preceq G$ as a consequence of $0\preceq G\preceq \one_{RB}$.

Finally, consider an arbitrary $(n,d)$ quantum communication code consisting of an encoder $\mathcal E_n$ and a decoder $\mathcal D_n$. Since $\N^{\otimes n}\in\cert$, we can apply \eqref{eq:cs} to the encoded input state
$\zeta=(\id_R\otimes\mathcal E_n)(\Phi_d)$. Let $\rho=(\id_R\otimes\N^{\otimes n})(\zeta)$ and $G = (\id_R\otimes\mathcal D_n^\dagger)(\Phi_d)$.
By the definition of the adjoint map, the entanglement fidelity satisfies
\begin{align*}
 F_e^{(n)} = \Tr\!\left[\Phi_d (\id_R\otimes\mathcal D_n)(\rho)\right] = \Tr\!\left[(\id_R\otimes\mathcal D_n^\dagger)
 (\Phi_d)\,\rho\right] = \Tr(\rho G) \leq\frac{1}{\sqrt d},
\end{align*}
where the inequality follows from~\eqref{eq:cs}. Consequently, for any code of rate $(\log d)/n\geq r>0$, we have $F_e\leq 2^{-nr/2}$. This establishes a strong converse at zero quantum capacity. Since $\cert$ contains all PPT channels and is closed under tensor products, the remaining assertion  follows from the closure of $\cert$ under tensor products. 
\end{proof}

\begin{corollary}[Forward one-way distillation]\label{cor:oneway}
The Choi state of every channel in $\cert$ has zero one-way distillable entanglement from the input side to the output side.
\end{corollary}
\begin{proof}
  Consider a one-way entanglement distillation protocol acting on
$n$ copies of the Choi state of $\N$, with classical communication
from Alice to Bob. Such a protocol can be described by a quantum
instrument $\{\mathcal A_x\}_x$ performed by Alice, followed by
a decoding channel $\mathcal D_x$ performed by Bob conditioned
on Alice's outcome $x$~\cite{Distillation,useful_state}.

Since Alice's instrument and $\N^{\otimes n}$ act on different
subsystems of $\Phi_{d_A}^{\otimes n}$, their order can be
interchanged. Thus, for each outcome $x$ occurring with
probability $p_x>0$, the conditional output state can be
written as
\[
 \omega_x=
 (\id_R\otimes\mathcal D_x\circ\N^{\otimes n})(\zeta_x),
\]
where
\[
 \zeta_x=\frac{1}{p_x}
 (\mathcal A_x\otimes\id_{A^n})(\Phi_{d_A}^{\otimes n})
\]
is a normalized state on $RA^n$.

Since~\eqref{eq:cs} holds for arbitrary input states and
decoding channels, we have
$\Tr(\Phi_d\omega_x)\leq d^{-1/2}$ for every $x$.
Averaging over all outcomes yields
\[
 \Tr\!\left[\Phi_d\sum_x p_x\omega_x\right]
 \leq\frac{1}{\sqrt d}.
\]
Consequently, no strictly positive one-way entanglement
distillation rate is achievable.
\end{proof}

\section{Zero Quantum Capacity for a Family of NPT Channels}\label{sec:solution}

We consider the parameter $p$ and the normalized Choi states in Ref.~\cite{DasBaeumlHorodecki2026}. Let 
\begin{equation}\label{eq:family}
\begin{aligned}
 a & = \frac1{12000},\qquad
 \theta = \frac{4 \one_{16}-\mathsf{S}_4}{60},\qquad
 \nu = \frac{8 \one_{16}-3 \mathsf{S}_4}{116},\\
 \xi_p & = (1-a-p)\sigma+a\theta+p\nu,\qquad 0\leq p\leq a\,.
\end{aligned}
\end{equation}
Here $\mathsf{S}_d$ is the swap operator for two $d$-dimensional systems. The state $\sigma$ is the rotated PPT key state specified in Appendix~\ref{app:key}, see also in~\cite{DasBaeumlHorodecki2026}. All three states have input marginal $\one_4/4$~\cite{Wernerstate}. Thus $\J_{\M_p}=4\xi_p$ defines a channel from dimension four to dimension four. The only properties of $\sigma$ needed for the capacity converse are its input marginal and positivity under partial transpose.

\begin{theorem}\label{thm:dbh}
For every fixed $p\in(0,1/12000]$, the channel $\M_p$ satisfies
\begin{equation}\label{eq:answer}
 \M_p\in\cert,\qquad Q(\M_p)=0 .
\end{equation}
The fidelity bound~\eqref{eq:converse} holds at every blocklength for the same $p$.
\end{theorem}

Using the identity $\mathsf{S}_4^{\Gamma_B}=4\Phi_4$, we obtain
\[
 \theta^{\Gamma_B}
 =\frac{\one_{16}-\Phi_4}{15}\succeq0.
\]
Since both $\sigma$ and $\theta$ are PPT, their corresponding channels belong to $\cert$. By the convexity of $\cert$, it therefore suffices to show that the channel $\V$ associated with the Werner state $\nu$ also belongs to $\cert$. This channel and its unnormalized Choi matrix are given by
\begin{equation}\label{eq:werner}
 \V(X)=\frac{8\Tr(X)\one_4-3X^{\mathsf T}}{29},
 \qquad
 \J_{\V}=4\nu=\frac{8\one_{16}-3\mathsf{S}_4}{29}.
\end{equation}

Since $K$ and $W_{\V}$ must coincide on $\ran V_A$ by~\eqref{eq:column}, we construct $K$ by replacing only the diagonal block of $W_{\V}$ on $(\ran V_A)^\perp$ with a scalar multiple of the identity. A suitable choice of this scalar ensures that both $K$ and $K^{\Gamma_A}$ are positive semidefinite.

\begin{lemma}\label{lem:projection}
Let $A$, $B$, and $C$ be four-dimensional quantum systems, and define
\begin{align*}
 F & = \mathsf{S}_{4,AB} \otimes \one_C,
 & W & = \J_{\V}\otimes\one_C=\frac{8 \one_{ABC}-3 F}{29},\\
 \Pi & = \one_A\otimes\Phi_{4,BC}
       =\frac{1}{4}V_A V_A^\dagger,
 &D&=\one_{ABC}-\Pi.
\end{align*}
Then, for every $\alpha\in[135/3364,5/29]$, the operator
\begin{equation}\label{eq:projection}
 K_\alpha=\Pi W\Pi+\Pi WD+DW\Pi+\alpha D
\end{equation}
is a feasible certificate for $\V$ in~\eqref{eq:test}. In particular, choosing $\alpha=1/8$ yields $K_\alpha\succ0$ and $K_\alpha^{\Gamma_A}\succ0$.
\end{lemma}

\begin{proof}
We verify the three feasibility conditions in~\eqref{eq:test}. First, since $\Pi$ is the orthogonal projection onto $\ran V_A$, we have $\Pi V_A=V_A$ and $D V_A=0$. It follows directly from~\eqref{eq:projection} that $K_\alpha V_A=WV_A$. Hence, by the trace-preserving property of $\V$,
\[
 V_A^\dagger K_\alpha V_A
 =V_A^\dagger W V_A=\one_A.
\]
Moreover, using $\Pi=V_A V_A^\dagger/4$, we obtain
\[
 \Pi W\Pi
 =\frac{1}{16}V_A(V_A^\dagger W V_A)V_A^\dagger
 =\frac14\Pi.
\]

Next, we establish the upper bound $K_\alpha\preceq W$. Since the eigenvalues of the swap operator are $\pm1$, we have $W\succeq(5/29)\one_{ABC}$. Consequently,
\begin{equation}\label{eq:major}
 W-K_\alpha
 =DWD-\alpha D
 \succeq\left(\frac{5}{29}-\alpha\right)D,
\end{equation}
which is positive semidefinite whenever $\alpha\leq5/29$.

It remains to establish the positivity of $K_\alpha$ and $K_\alpha^{\Gamma_A}$. We treat both operators simultaneously by exploiting the fact that $\Pi$ and $D$ act trivially on system $A$. Thus, partial transposition on $A$ simply replaces $F$ in~\eqref{eq:projection} by
\[
 F^{\Gamma_A}=4\Phi_{4,AB}\otimes\one_C.
\]
For either $X=F$ or $X=F^{\Gamma_A}$, we claim that
\begin{equation}\label{eq:pid}
 \Pi X\Pi=\frac14\Pi,\qquad
 \Pi X^2\Pi=\Pi,\qquad
 \Pi XDX\Pi=\frac{15}{16}\Pi.
\end{equation}
Indeed, the first identity follows from
\[
 \Tr_B\mathsf{S}_{4,AB}
 =\Tr_B(4\Phi_{4,AB})=\one_A,
\]
together with the definition of $\Pi$. The second follows from $F^2=\one_{ABC}$ and $(F^{\Gamma_A})^2=4F^{\Gamma_A}$. Finally, since $D=\one_{ABC}-\Pi$, we have
\[
 \Pi XDX\Pi
 =\Pi X^2\Pi-(\Pi X\Pi)^2
 =\frac{15}{16}\Pi.
\]

With respect to the orthogonal decomposition $\ran\Pi\oplus\ran D$, both $K_\alpha$ and $K_\alpha^{\Gamma_A}$ have the block representation
\[
 \begin{pmatrix}
 \dfrac{1}{4}\Pi & -\dfrac{3}{29}\Pi XD\\[2mm]
 -\dfrac{3}{29}DX\Pi & \alpha D
 \end{pmatrix},
\]
where $X=F$ and $X=F^{\Gamma_A}$, respectively. For $\alpha>0$, the lower-right block is positive definite on $\ran D$. By the Schur complement criterion, the above block matrix is positive semidefinite if and only if
\begin{align*}
 \frac{1}{4}\Pi -\frac{9}{29^2\alpha}\Pi XDX \Pi =
 \left(\frac{1}{4}-\frac{135}{16\cdot29^2\alpha}\right) \Pi \succeq 0,
\end{align*}
where we have used~\eqref{eq:pid}. This condition is equivalent to
\[
 \alpha\geq\frac{135}{4\cdot29^2}
 =\frac{135}{3364}.
\]
Combining this lower bound with~\eqref{eq:major} proves that $K_\alpha$ satisfies all the constraints in~\eqref{eq:test} whenever
\[
 \frac{135}{3364}\leq\alpha\leq\frac5{29}.
\]
In particular, $\alpha=1/8$ lies strictly inside this interval, so both Schur complements are positive definite. Hence $K_{1/8}\succ0$ and $K_{1/8}^{\Gamma_A}\succ0$.
\end{proof}

The significance of Lemma~\ref{lem:projection} lies in the fact that the only NPT component in the decomposition of $\xi_p$ admits a certificate satisfying~\eqref{eq:test}. The convexity of $\cert$ then allows us to extend this certificate to the entire channel family.

\begin{proof}[Proof of Theorem~\ref{thm:dbh}]
Since $\sigma$ and $\theta$ are PPT, the corresponding channels admit the certificates $4\sigma\otimes\one_C$ and $4\theta\otimes\one_C$, respectively. Combining these certificates with $K_{1/8}$ from Lemma~\ref{lem:projection}, we construct
\begin{equation}\label{eq:mixture}
 K(p)=(1-a-p)(4\sigma\otimes\one_C)
       +a(4\theta\otimes\one_C)+pK_{1/8}.
\end{equation}
For every $0<p\leq a$, the coefficients in~\eqref{eq:mixture} are nonnegative and sum to one. By linearity, $K(p)$ satisfies all the constraints in~\eqref{eq:test}, establishing that $\M_p\in\cert$ Furthermore, for each fixed $p$, the operator $K(p)^{\otimes n}$ is a feasible certificate for $\M_p^{\otimes n}$ for every $n\geq1$. Theorem~\ref{thm:criterion} therefore implies
\[
 Q(\M_p)=0,\qquad \forall\,p\in(0,1/12000].
\]

We next establish the full rank and NPT properties of $\xi_p$, following~\cite{DasBaeumlHorodecki2026}. Since $\theta\succeq\one_{16}/20$, we have
\[
 \xi_p\succeq a\theta
 \succeq\frac{a}{20}\one_{16}\succ0,
\]
and hence $\xi_p$ has full rank. As shown in Appendix~\ref{app:key}, $\sigma^{\Gamma_B}=\sigma$ and $\sigma\ket{\phi_4}=0$. Using the identity $\mathsf{S}_4^{\Gamma_B}=4\Phi_4$, we obtain
\[
 \xi_p^{\Gamma_B}
 =(1-a-p)\sigma
 +\frac{a}{15}(\one_{16}-\Phi_4)
 +\frac{p}{116}(8\one_{16}-12\Phi_4).
\]
Since $\Phi_4=\ket{\phi_4}\bra{\phi_4}$, it follows that
\[
 \xi_p^{\Gamma_B}\ket{\phi_4}
 =-\frac{p}{29}\ket{\phi_4}.
\]
On the orthogonal complement of $\ket{\phi_4}$, the second term is strictly positive and the remaining terms are positive semidefinite. Consequently, $\xi_p^{\Gamma_B}$ has exactly one negative eigenvalue, equal to $-p/29$, for every $0<p\leq a$.
\end{proof}

Theorem~\ref{thm:dbh} provides an affirmative answer to Open Problem~S4 of~\cite{DasBaeumlHorodecki2026} throughout the entire parameter interval. The essential observation is that a single certificate $K(p)$ suffices to establish zero quantum capacity at every blocklength for each fixed $p>0$ in the family. This removes the dependence of the channel parameter on the prescribed number of channel uses in~\cite{DasBaeumlHorodecki2026}.

The certificate in~\eqref{eq:mixture} remains valid at the PPT endpoint $p=0$. More generally, the closure of $\cert$ under convex combinations implies that every convex mixture of $\V$ and a PPT channel with the same input and output dimensions has zero quantum capacity. This conclusion relies
solely on the convexity of the semidefinite constraints in~\eqref{eq:test}, without requiring any convexity assumption on quantum capacity.

To illustrate the advantage of the generalized PPT criterion, consider the conventional transposition bound~\cite{TranspositionBound} for quantum capacity, which states that for every channel $\M_p$,
\[
 Q(\M_p)\leq\log\|T_B\circ\M_p\|_\diamond,
\]
where $T_B$ denotes transposition on the output system $B$. Evaluating the diamond norm on the maximally entangled state $\Phi_4$ yields
\begin{align*}
 \|T_B\circ\M_p\|_\diamond \geq\|(\id_A\otimes T_B\circ\M_p)(\Phi_4)\|_1
 =\|\xi_p^{\Gamma_B}\|_1 = 1 + \frac{2p}{29},
\end{align*}
where the last equality follows from the fact that $\xi_p^{\Gamma_B}$ has exactly one negative eigenvalue, equal to $-p/29$. Consequently, the conventional transposition bound is strictly positive for every $p\in(0,1/12000]$ and therefore fails to certify zero quantum capacity throughout this interval. The generalized PPT criterion establishes $Q(\M_p)=0$ for every such $p$.

We can also derive a strictly positive lower bound on the max-Rains information. For a bipartite state $\rho_{AB}$, the max-Rains relative entropy has the semidefinite representation~\cite{SDPBoundQ2,Berta2018,XRDistillable}
\[
 R_{\max}(A;B)_\rho
 =\log\min_{Z\succeq\rho}\|Z^{\Gamma_B}\|_1 .
\]
The channel max-Rains information maximizes this quantity over pure input states with a reference system. The maximally entangled input therefore gives $R_{\max}(\M_p)\geq R_{\max}(A;B)_{\xi_p}$.

To evaluate the latter quantity, set $H=\one_{16}-2\Phi_4$.
Then $\|H\|_\infty=1$ and
$H^{\Gamma_B}=\one_{16}-\mathsf{S}_4/2\succeq0$.
For every $Z\succeq\xi_p$, trace-norm duality gives
\begin{align*}
 \|Z^{\Gamma_B}\|_1 \geq \Tr(HZ^{\Gamma_B}) = \Tr(H^{\Gamma_B}Z)
 \geq \Tr(H^{\Gamma_B}\xi_p) = 1+\frac{2p}{29}.
\end{align*}
Equality holds for $Z=\xi_p$ for $p>0$. We conclude that
\[
 R_{\max}(\M_p)\geq R_{\max}(A;B)_{\xi_p}
 =\log\!\left(1+\frac{2p}{29}\right)>0 .
\]
Thus neither upper bound detects the vanishing of $Q(\M_p)$
for $0<p\leq1/12000$.

\section{Consequences of the Generalized PPT Criterion}
\label{sec:consequences}

\subsection{Superactivation of Quantum Capacity}

Das, B\"auml, and Horodecki established that every channel $\M_p$ in the parameter interval $0<p\leq1/12000$ has strictly positive private capacity and exhibits strict superadditivity of quantum capacity when paired with a four-dimensional half-erasure channel~\cite{DasBaeumlHorodecki2026}. Combining their results with Theorem~\ref{thm:dbh}, we obtain the following consequence.

\begin{corollary}\label{cor:superactivation}
For every $0<p\leq1/12000$, the channel $\M_p$ satisfies
\[
 Q(\M_p)=0,\qquad P(\M_p)>0.
\]
Moreover, let $\mathcal E_{1/2,4}$ denote the four-dimensional erasure channel with erasure probability $1/2$. Then
\begin{equation}
 Q(\M_p)=Q(\mathcal E_{1/2,4})=0,\qquad Q(\M_p\otimes\mathcal E_{1/2,4})>0.
\end{equation}
\end{corollary}

\begin{proof}
By Theorem~\ref{thm:dbh}, we have $Q(\M_p)=0$. The half-erasure channel is self-complementary and therefore has zero quantum capacity. On the other hand, Proposition~S9 and Theorem~S14 of~\cite{DasBaeumlHorodecki2026} establish, respectively, that
\[
 P(\M_p)>\frac{1549}{150000}
\]
and
\[
 Q(\M_p\otimes\mathcal E_{1/2,4})
 \geq Q^{(1)}(\M_p\otimes\mathcal E_{1/2,4})
 >\frac{1549}{300000}.
\]
This proves the assertion.
\end{proof}

Corollary~\ref{cor:superactivation} establishes superactivation of quantum capacity throughout the entire parameter interval of the NPT channel family introduced in~\cite{DasBaeumlHorodecki2026}.

\subsection{Comparison With Complementary-Channel Criteria}

Zhu and Wang~\cite{ZhuWang} introduced complete observable
shadowing as a sufficient condition for the vanishing
of both quantum and private capacities. We show that
their criterion and the generalized PPT criterion are
incomparable.

\begin{proposition}\label{prop:incomparable}
Neither the generalized PPT criterion nor the complete observable shadowing criterion of Zhu and Wang~\cite{ZhuWang} implies the other.
\end{proposition}
\begin{proof}
For every $0<p\leq1/12000$, Theorem~\ref{thm:dbh} establishes that $\M_p\in\cert$. However, Corollary~\ref{cor:superactivation} gives $P(\M_p)>0$. Since complete observable shadowing by the complementary channel implies zero private capacity~\cite{ZhuWang}, $\M_p$ cannot satisfy their criterion.

Conversely, the half-erasure channel $\mathcal E_{1/2,4}$ is self-complementary and hence satisfies the complete observable shadowing criterion. Suppose that $\mathcal E_{1/2,4}\in\cert$. By the closure of $\cert$ under tensor products, we would have
\[
 \M_p\otimes\mathcal E_{1/2,4}\in\cert,
\]
which implies
\[
 Q(\M_p\otimes\mathcal E_{1/2,4})=0.
\]
This contradicts Corollary~\ref{cor:superactivation}. Therefore, $\mathcal E_{1/2,4}\notin\cert$.
\end{proof}

\section{Conclusion}

We have established a semidefinite criterion for zero quantum capacity that strictly generalizes the PPT criterion. The central observation is that positivity under partial transposition can be imposed on an auxiliary operator while preserving the matrix elements required to evaluate entanglement fidelity. The resulting criterion is closed under convex combinations and tensor products and yields an exponential strong converse at zero quantum capacity.

As an application, we have resolved the problem~S4 in~\cite{DasBaeumlHorodecki2026} throughout the entire parameter interval. The resulting channels have negative partial transpose, zero quantum capacity, and strictly positive private capacity. We have also established that our criterion and the complete observable shadowing criterion of~\cite{ZhuWang} capture distinct mechanisms
for zero quantum capacity.

Several questions remain open. In particular, it would be interesting to characterize the class of channels admitting such semidefinite certificates and to determine whether further relaxations can yield more general criteria for zero quantum capacity. Another important question is whether the present approach can be extended to two-way assisted quantum communication. Such an
extension could provide further insight into the relationship between quantum capacity and the distillability of NPT states.

\appendix[Construction of the PPT Key State]
\label{app:key}

In this appendix, we present the explicit construction of the PPT state $\sigma$ appearing in~\eqref{eq:family} and establish the properties required in the proof of Theorem~\ref{thm:dbh}. The construction is based on the Hadamard key state introduced by Horodecki \emph{et al.}~\cite{HorodeckiChannel2}, followed by a local unitary transformation on Bob's shield system, as described in~\cite{DasBaeumlHorodecki2026}.

Let $A=A_kA_s$ and $B=B_kB_s$, where $A_k$ and $B_k$ denote the key systems, while $A_s$ and $B_s$ denote the shield systems. Each subsystem is two-dimensional. Define the following operators on the joint shield system $A_sB_s$:
\begin{align*}
 P_s &= \proj{00}+\proj{11},\\
 L_0 &= \proj{00}-\proj{11}
       +\ket{01}\bra{10}+\ket{10}\bra{01},\\
 L_1 &= \frac{1}{\sqrt{2}}\bigl(
        \proj{00}-\proj{11}
        +\ket{00}\bra{11}+\ket{11}\bra{00}\bigr).
\end{align*}
Let $q=2-\sqrt{2}$. In the ordered computational basis $\{\ket{00},\ket{01},\ket{10},\ket{11}\}$ of the joint key system $A_kB_k$, the Hadamard key state admits the block representation
\begin{equation}\label{eq:key}
 \tau_0=\frac{1}{2}
 \begin{pmatrix}
  q\one_4/4 & 0 & 0 & qL_0/4\\
  0 & (1-q)P_s/2 & (1-q)L_1/2 & 0\\
  0 & (1-q)L_1/2 & (1-q)P_s/2 & 0\\
  qL_0/4 & 0 & 0 & q\one_4/4
 \end{pmatrix},
\end{equation}
where each block acts on $A_sB_s$.

The operators $L_0$ and $L_1$ satisfy
\[
 L_0^2=\one_4,\qquad L_1^2=P_s,
\]
which imply $\one_4\pm L_0\succeq0$ and $P_s\pm L_1\succeq0$. Consequently, $\tau_0\succeq0$. A direct calculation further gives
\[
 \Tr_B\tau_0=\frac{\one_A}{4},\qquad
 \Tr_A\tau_0=\frac{\one_B}{4}.
\]
Moreover, using the identities
\[
 L_0^{\Gamma_{B_s}}=\sqrt{2}L_1,\qquad
 L_1^{\Gamma_{B_s}}=\frac{1}{\sqrt{2}}L_0,
\]
together with $q/\sqrt{2}=1-q$, we obtain $\tau_0^{\Gamma_B}=\tau_0$. Hence $\tau_0$ is a PPT state with maximally mixed marginals.

We now apply a local unitary transformation to Bob's shield system. With respect to the bipartition $A_kA_s:B_kB_s$, define
\begin{equation}\label{eq:rotation}
 \sigma=U\tau_0 U^\dagger,
 \qquad
 U=\one_{A_kA_sB_k}\otimes J_{B_s},
\end{equation}
where $J=\ket{1}\bra{0}-\ket{0}\bra{1}.$ Since $J$ is a real unitary operator, this transformation preserves both the maximally mixed marginals and invariance under partial transposition. In particular,
\[
 \Tr_B\sigma=\frac{\one_A}{4},\qquad
 \Tr_A\sigma=\frac{\one_B}{4},\qquad
 \sigma^{\Gamma_B}=\sigma.
\]

The purpose of this transformation is to ensure that the maximally entangled vector $\ket{\phi_4}$ lies in the kernel of $\sigma$. To see this, let
\[
 \ket{\phi_2}=\frac{\ket{00}+\ket{11}}{\sqrt{2}},
 \qquad
 \ket{\Psi^-}=\frac{\ket{01}-\ket{10}}{\sqrt{2}}.
\]
Since $L_0\ket{\Psi^-}=-\ket{\Psi^-}$, it follows from~\eqref{eq:key} that
\[
 \tau_0\bigl(
 \ket{\phi_2}_{A_kB_k}\otimes
 \ket{\Psi^-}_{A_sB_s}\bigr)=0.
\]
Furthermore,
\[
 (\one_{A_s}\otimes J_{B_s})\ket{\Psi^-}_{A_sB_s}
 =-\ket{\phi_2}_{A_sB_s}.
\]
Upon regrouping the subsystems as $A_kA_s:B_kB_s$, we have
\[
 \ket{\phi_2}_{A_kB_k}\otimes
 \ket{\phi_2}_{A_sB_s}
 =\ket{\phi_4}_{AB}.
\]
Combining these observations yields
\begin{equation}\label{eq:kernel}
 \sigma\ket{\phi_4}_{AB}=0.
\end{equation}

\section*{Acknowledgment}
This work is supported by National Natural Science Foundation of China No. 12601223. The author formulated the research problem, proposed directions for its investigation, and led the study. OpenAI Codex assisted with formulating the generalized PPT criterion and developing its fidelity proof in Section II. In Section III, OpenAI Codex assisted in deriving an explicit semidefinite certificate for zero unassisted quantum capacity of the NPT channel family introduced by Das, Bäuml, and Horodecki. It also assisted with checking the calculations in the Appendix and revising the manuscript. The author verified and refined all proofs and takes full responsibility for the accuracy and integrity of the work.

\bibliographystyle{IEEEtran}
\bibliography{reference}

\end{document}